\documentclass[a4paper,USenglish,cleveref]{lipics-v2021}
\usepackage{tikz}
\usepackage[appendix=append,bibliography=common ]{apxproof}
\usepackage{lmodern} 
\DeclareFontShape{T1}{lmr}{m}{scit} { <-> ssub * cmr/m/sc }{} %
\newtheoremrep{theorem}{Theorem}
\newtheoremrep{lemma}{Lemma}

\title {On classes of temporal interval graphs} %
\titlerunning{On classes of temporal interval graphs} %
\author{Jessica Enright}{School of Computing Science, University of Glasgow}{jessica.enright@glasgow.ac.uk}{https://orcid.org/0000-0002-0266-3292}{Partly supported by EPSRC grants  EP/T004878/1 and EP/V032305/1}
\author{David C. Kutner}{Department of Computer Science, Durham University, Durham, UK}{david.c.kutner@durham.ac.uk}{https://orcid.org/0000-0003-2979-4513}{Partly supported by EPSRC grant EP/T004878/1 and by Leverhulme Trust Research Project Grant grant RPG-2025-400.}
\author{Kitty Meeks}{School of Computing Science, University of Glasgow}{kitty.meeks@glasgow.ac.uk}{https://orcid.org/0000-0001-5299-3073}{Partly supported by EPSRC grants  EP/T004878/1 and EP/V032305/1}
\author{Ella Yates}{School of Computing Science, University of Glasgow, Glasgow, UK}{3032195Y@student.gla.ac.uk}{https://orcid.org/0009-0000-7979-0401}{}
\authorrunning{J. Enright, D. Kutner, K. Meeks, and E. Yates} %

\Copyright{Jessica Enright, David C. Kutner, Kitty Meeks and Ella Yates} %



\category{} %

\relatedversion{} %

\hideLIPIcs
\nolinenumbers %

\EventEditors{}
\EventNoEds{2}
\EventLongTitle{}
\EventShortTitle{}
\EventAcronym{}
\EventYear{}
\EventDate{}
\EventLocation{}
\EventLogo{}
\SeriesVolume{}
\ArticleNo{}

\begin{document}

\maketitle

\begin{abstract}
An interval graph is a graph whose vertices can be represented by a set of intervals on the real line such that two vertices are adjacent if and only if their intervals intersect. 
Fluschnik, Molter, Niedermeier, Renken, and Zschoche (TCS, 2020)
generalised this concept to temporal graphs, requiring that at every time step the graph admits an interval representation, and also introduced several subclasses of temporal interval graphs: order-preserving, unit, and unit order-preserving temporal interval graphs. 
Hermelin, Itzhaki, Molter, and Niedermeier (TCS, 2023)
showed that temporal versions of clique and independent set are tractable on order-preserving temporal interval graphs. 

We introduce a new subclass of temporal interval graphs called fixed length temporal interval graphs and establish relationships between this class and the previously studied subclasses, as well as showing that such graphs are hard to recognise. We further show that temporal dominating set and a specific temporal version of feedback vertex set are polynomial-time solvable on order-preserving temporal interval graphs but NP-hard on fixed length temporal interval graphs.

\end{abstract}

\medskip
\noindent\textcolor{lipicsGray}{\fontsize{9}{12}\sffamily\bfseries On the use of AI tools:\enskip}{\small
No GenAI tools were used in the preparation of this manuscript.
}

\section{Introduction}
An interval graph, as introduced by Haj\'os~\cite{hajos1957uber}, is a graph whose vertices can be represented by a set of intervals on the real line such that two vertices are adjacent if and only if their intervals intersect. These graphs have been studied extensively and have applications in areas ranging from scheduling~\cite{bar2001unified} to modelling food webs~\cite{cohen2020food} to DNA mapping~\cite{zhang1994algorithm}. 
Interval graphs are a restrictive type of chordal graph, meaning every cycle of length four or more in an interval graph must have a chord. This structure means interval graphs often have efficient algorithms for problems that are computationally intractable on graphs in general: examples include the graph isomorphism problem~\cite{booth1976testing}, finding a feedback vertex set~\cite{CHINLUNGLU1997107}, and finding a dominating set~\cite{chang1998efficient}. 

Temporal graphs allow us to model graphs that change over time.  
A temporal graph $\mathcal{G}$ consists of a static graph, sometimes called the \emph{underlying graph} $G_\downarrow=(V,E)$, and an assignment of times $\lambda:V \rightarrow 2^\mathbb{N}$. The static graph at time $t$ with vertices $V$ and all edges active at time $t$ is called the \emph{snapshot} of $\mathcal{G}$ at time $t$, also written as $G_t$.
Given that many problems are intractable on temporal graphs it is natural to ask whether the idea of interval representations can be exploited to identify tractable cases for natural problems.

Temporal interval graphs, defined to be graphs where every snapshot is an interval graph, were introduced by Fluschnik, Molter, Niedermeier, Renken, and Zschoche~\cite{fluschnik2020temporal}.  %
Unfortunately, many temporal problems are known to remain intractable even when every snapshot has highly restricted structure: for example, having only one or two edges in each snapshot, which implies it is an interval graph. Thus, the authors defined a subclass of temporal interval graphs, called order-preserving temporal interval graphs, which requires the ordering of intervals to be consistent between snapshots. Hermelin, Itzhaki, Molter, and Niedermeier~\cite{hermelin2023temporal} showed that \textsc{Temporal $\Delta$ Clique} and \textsc{Temporal $\Delta$ Independent Set} can both be solved in linear time on order-preserving temporal interval graphs.
In the static setting, unit interval graphs are a well-studied subclass of interval graphs that require all intervals are of unit length.
Fluschnik et al. \cite{fluschnik2020temporal} translated this notion to the temporal setting, defining both unit temporal interval graphs and unit order-preserving temporal interval graphs, and showed that the latter can be recognised in linear time.

\begin{figure}[ht]
    \centering

    \includegraphics[page=9,width=\linewidth]{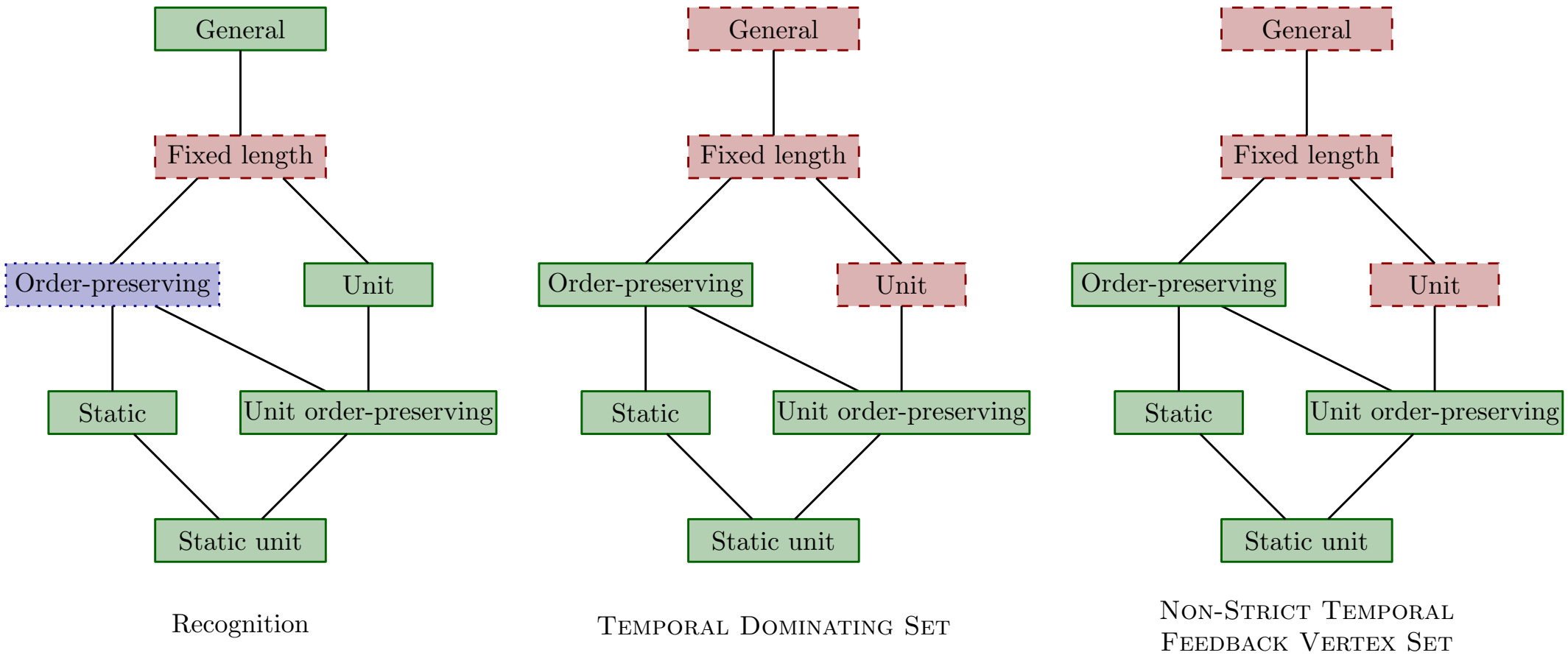}
    \caption{Containment of temporal interval graph classes and complexity status of recognition, \textsc{Temporal Dominating Set}, and \textsc{Non-Strict Temporal Feedback Vertex Set}. Solid green boxes mean polynomial-time, dashed red-boxes NP-hardness, and the dotted blue box is open.}
\label{fig:containment-and-complexity}
\end{figure}

Here we further develop the theory of temporal interval graphs. We begin by introducing another class of temporal interval graphs, called \emph{fixed length temporal interval graphs}, which require consistency of interval lengths between snapshots: specifically we require an interval representation for each snapshot such that each vertex corresponds to an interval of the same length across all timesteps. We show how this class relates to other classes of temporal interval graphs and further demonstrate that graphs in this class are NP-hard to recognise. We go on to explore the complexity of some temporal problems on different classes of temporal interval graphs.
We show that both \textsc{Temporal Dominating Set} (recently the subject of study in \cite{HKMS26}) and a specific temporal version of \textsc{Feedback Vertex Set}, called \textsc{Non-Strict Temporal Feedback Vertex Set}, are polynomial-time solvable on order-preserving temporal interval graphs, but NP-hard on unit temporal interval graphs, and hence also on fixed length temporal interval graphs.  We summarise these results in Figure \ref{fig:containment-and-complexity}.

The remainder of this paper is organised as follows: in Subsection~\ref{subsec:prelims} we give preliminaries and formal definitions. In Section~\ref{sec:classes}, we show how the classes of temporal interval graphs are related and discuss recognition of these classes. In Section~\ref{Sect:DS}, we give a complete classification of the tractability of \textsc{Temporal Dominating Set} on different classes of temporal interval graphs. Finally in Section~\ref{Sect:FVS}, we give a complete classification of the tractability of \textsc{Non-Strict Temporal Feedback Vertex Set} on different classes of temporal interval graphs. Full proofs of results marked with $(\star)$ are deferred to the appendix.

\subsection{Preliminaries}\label{subsec:prelims}
A graph $G=(V,E)$ is an \emph{interval graph} if there is a bijection $\rho$ from the vertices $V$ to a set of intervals $\mathcal{S}$ on a linearly ordered set (usually the real line) such that for $v_i,v_j \in V$ with corresponding intervals $S_i,S_j \in \mathcal{S}$ respectively we have that $v_iv_j\in E$ if and only if $S_i \cap S_j \neq \emptyset$.
Such a bijection $\rho$ is called an \emph{interval representation}; for each vertex $v_i \in V$ with $\rho(v_i)=S_i$, we let $a^\rho_i$ be the left-hand endpoint of $S_i$ and $b^\rho_i$ be the right-hand endpoint, and we denote the length of the interval, by $len^\rho(v_i) := b^\rho_i-a^\rho_i$.
For a set $X$ of vertices we denote by $len^\rho(X)$ the length from the start of the first interval representing a vertex in $X$ to the end of the last interval, that is $len^\rho(X):=\max_{v_i\in X}b^\rho_i-\min_{v_i\in X}a^\rho_i$.  Because we are concerned mainly with the intersection of these objects, to avoid confusion we assume throughout that no two intervals share an endpoint.

A temporal graph $\mathcal{G}$ consists of a static graph, sometimes called the \emph{underlying graph} $G_\downarrow=(V,E)$ and an assignment of times $\lambda:V \rightarrow 2^{[\Lambda]}$, where the \emph{lifetime} $\Lambda$ is the latest time at which any edge is active. %
When considering a temporal graph as the input to a computational problem we will assume that it is represented as a sequence of snapshots, so the input has size $\mathcal{O}(n^2\Lambda)$ for a graph with $n$ vertices and lifetime $\Lambda$; in particular we consider an algorithm to run in polynomial time if its running time is polynomial in both $n$ and $\Lambda$.

Fluschnik et al. \cite{fluschnik2020temporal} defined three classes of temporal interval graphs.  A temporal graph $\mathcal{G}$ is a 
 \emph{temporal interval graph} if every snapshot $G_t$ of $\mathcal{G}$ is an interval graph. If there exists a representation in which each interval has unit length, it is said to be a \emph{unit temporal interval graph}.  A temporal interval graph is an \emph{order-preserving temporal interval graph} if there exists a total ordering of the vertices $<_V$ such that, for every snapshot $G_t$, there is an interval representation $\rho_t$ with the property that, for all $v_i,v_j\in V$ where $v_i<_Vv_j$, it holds that $a^{\rho_t}_i<a^{\rho_t}_j$; we say that such a representation \emph{respects the order $<_V$}.
 A temporal interval graph is a \emph{unit order-preserving temporal interval graph} if it admits such an ordering and moreover at each time it has a representation that respects this ordering in which each interval has unit length.
 In a slight abuse of terminology we consider static (unit) interval graphs to be the subclass of (unit) temporal interval graphs where each member has exactly one snapshot.

We define an additional class:
\begin{definition}
We say $\mathcal{G}$ admits a function $l:V \rightarrow \mathbb{Q}$ as a \emph{fixed length function} if every snapshot $G_t$ admits a representation $\rho_t$ with $len^{\rho_t}(v)=l(v)$ for all $v\in V$. If there exists a fixed length function $l$ such that $\mathcal{G}$ admits $l$ then $\mathcal{G}$ is a \emph{fixed length temporal interval graph}.
\end{definition}

\section{Classes of temporal interval graphs: relationships and recognition}\label{sec:classes}
In this section we examine the relationships between classes of temporal interval graphs. %
We show that the class 
we have introduced, 
fixed length temporal interval graphs, is non-trivial and strictly contains all order-preserving temporal interval graphs and unit temporal interval graphs. We then show that these latter two classes are incomparable, from which we can build a hierarchy of all the classes of temporal interval graphs defined so far. 
Finally, we consider another natural restriction on temporal interval graphs, namely that the left-hand endpoint of the interval representing each vertex must not change between timesteps, and show that this gives rise to precisely the class of order-preserving temporal interval graphs.

We begin with an auxiliary result which allows us to deduce relationships between lengths of certain intervals in any interval representation of a graph containing a specific subgraph.
\begin{lemmarep}[\(\star\)]\label{lem:not fl}
Let $G$ be an interval graph, with $S = \{v_1,\dots,v_5\} \subset V(G)$.  Suppose that $S$ induces a path $v_1,\dots,v_5$ in $G$, and that there exists a set $X \subset V(G) \setminus S$ such that, for all $x \in X$, the neighbourhood of $x$ in $S$ is $\{v_3\}$.  Then, for any interval representation $\rho$ of $G$, $len^\rho(v_3) > len^\rho(X)$.
\end{lemmarep}
\begin{proof}
Let $\rho$ be any interval representation of $G$.  For each vertex $v_i$, let $a_i$ and $b_i$ denote the left-hand and right-hand endpoints respectively $\rho(v_i)$.
Let $a^\rho_X=\min_{v_i\in X}a^\rho_i$ and let $b^\rho_X=\max_{v_i\in X}b^\rho_i$, then $b^\rho_X-a^\rho_X=len^\rho(X)$.

As every interval representation has a mirrored interval representation with the same lengths, without loss of generality we can let $a^{\rho}_1<a^{\rho}_3$, as $v_1$ and $v_3$ are non adjacent this gives us that $b_1<a_3$. The edges $v_1v_2$ and $v_2v_3$ mean $\rho(v_2)$ must intersect both $\rho(v_1)$ and $\rho(v_3)$ implying that $a^{\rho}_2<b^{\rho}_1<a^{\rho}_3<b^{\rho}_2$. %
Any interval that contains $a^{\rho}_3$ therefore also intersects the interval representation of $v_2$.
As every vertex $v_i\in X$ is adjacent to $v_3$ but not $v_2$, the intervals representing vertices in $X$ must intersect $\rho(v_3)$ but not $a^\rho_3$, which gives us that for any $v_i\in X$, $a^\rho_3<a_i^\rho$ and therefore that $a^\rho_3<a_X^\rho$.

Similarly, $v_4$ is adjacent to $v_3$ but not $v_2$ so $a^{\rho}_3<a^{\rho}_4<b^{\rho}_3$; additionally $v_4$ is adjacent to $v_5$ which is not adjacent to $v_3$ so the interval representing $v_4$ cannot be fully contained in the interval representing $v_3$, meaning $b^{\rho}_3<b^{\rho}_4$. 
Therefore, any interval that contains $b^{\rho}_3$ must intersect the interval representing of $v_4$. 
For every vertex $v_i\in X$ we know that $v_4$ and $v_i$ are non-adjacent and $v_i$ is adjacent to $v_3$, so we must have $b^{\rho}_i<b^{\rho}_3$.
Thus, $b^{\rho}_X<b^{\rho}_3$.
Combining the facts that $a^{\rho}_3<a^{\rho}_X$ and $b^{\rho}_X<b^{\rho_1}_3$ gives us that $len^{\rho}(v_3)=b^{\rho}_3-a^{\rho}_3>b^{\rho}_X-a^{\rho}_X=len^{\rho}(X)$, as required.
\end{proof}

\begin{figure}[ht]
    \centering
    \includegraphics[page=13,width=.8\linewidth]{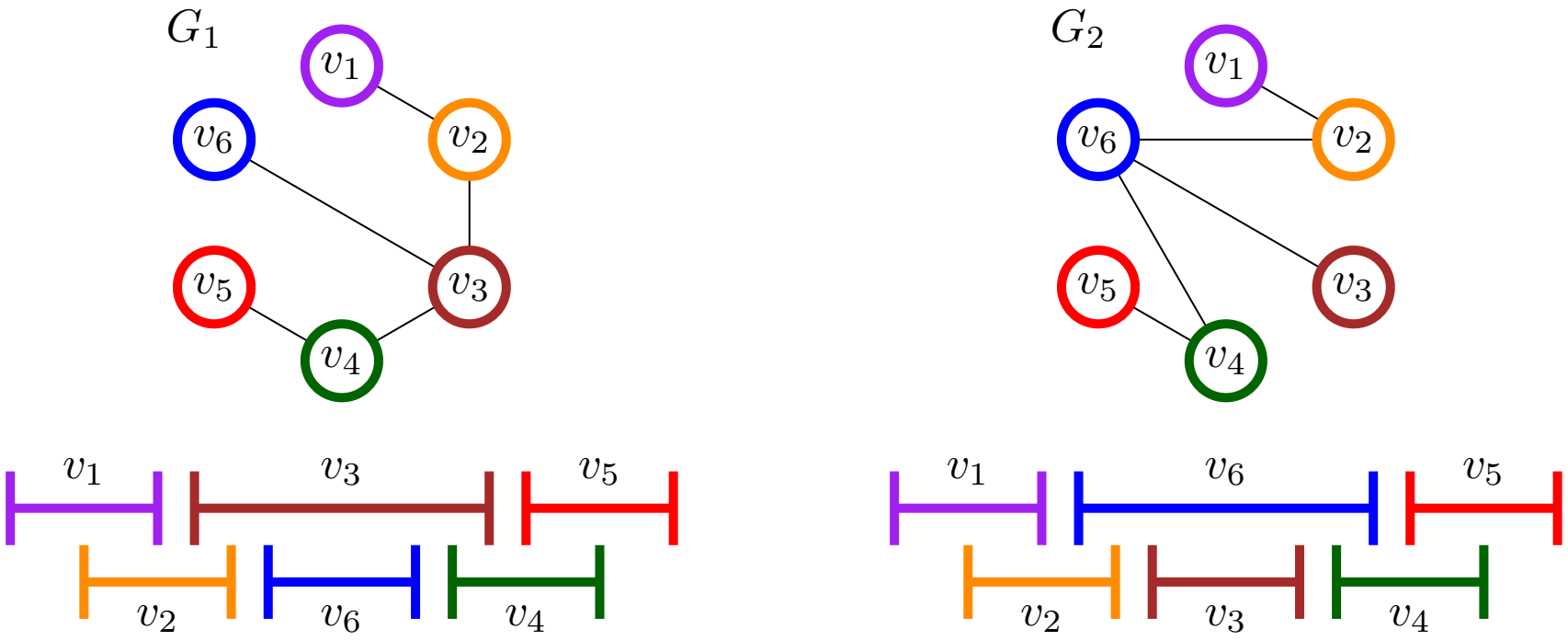}
    \caption{Top: snapshots $G_1,G_2$ of a temporal interval graph $\mathcal{G}$ which is not a fixed length temporal interval graph. Bottom: interval representations of $G_1$ and $G_2$.}
    \label{fig:not-fixed-length}
\end{figure}

Using this result we can now show that fixed length temporal interval graphs are a strict subset of general temporal interval graphs.

\begin{lemmarep}[\(\star\)]
There exist temporal interval graphs that are not fixed length temporal interval graphs.
\end{lemmarep}
\begin{proof}
Let $\mathcal{G}$ be a temporal graph on vertex set $v_1$ to $v_6$ with two snapshots $G_1$ and $G_2$. 
Denote the edges of $G_1$ and $G_2$ by $E_1$ and $E_2$ respectively: let $E_1=\{v_1v_2,v_2v_3,v_3v_4,v_3v_6,v_4v_5\}$, that is the path $v_1,v_2,v_3,v_4,v_5$ and the edge $v_3v_6$, and let $E_2=\{v_1v_2,v_2v_6,v_3v_6,v_4v_6,v_4v_5\}$, that is the path $v_1,v_2,v_6,v_4,v_5$ and the edge $v_3v_6$. These snapshots are shown in Figure~\ref{fig:not-fixed-length}.

First, we show this is a temporal interval graph by building interval representations; one example of possible interval representations is shown in Figure~\ref{fig:not-fixed-length} (bottom). We give an explicit construction: let $\rho_1$ be defined by $\rho_1(v_1)=[0,2]$, $\rho_1(v_2)=[1,4]$, $\rho_1(v_3)=[3,8]$, $\rho_1(v_4)=[7,10]$, $ \rho_1(v_5)=[9,11]$ and $\rho_1(v_6)=[5,6]$; it is clear that these intervals intersect exactly when two vertices are adjacent in $G_1$, so $\rho_1$ is an interval representation of $G_1$.
Let $\rho_2$ be  defined by $\rho_2(v_1)=[0,2]$, $\rho_2(v_2)=[1,4]$, $\rho_2(v_3)=[5,6]$, $\rho_2(v_4)=[7,10]$, $ \rho_2(v_5)=[9,11]$ and $\rho_2(v_6)=[3,8]$, and observe once again that these intervals intersect exactly when two vertices are adjacent in $G_2$, so $\rho_2$ is an interval representation of $G_2$.

Now we show $\mathcal{G}$ is not a fixed length temporal interval graph. Applying Lemma~\ref{lem:not fl} to $G_1$ gives us that, for any representation $\rho_1$ of $G_1$, $len^{\rho_1}(v_3)<len^{\rho_1}(v_6)$. Similarly applying Lemma~\ref{lem:not fl} to $G_2$ gives us that, for any representation $\rho_2$ of $G_2$, $len^{\rho_2}(v_6)<len^{\rho_2}(v_3)$. 
Suppose $\mathcal{G}$ is a fixed length temporal interval graph, then there is a function $l:V\rightarrow \mathbb{Q}$ such that $l(v_3)=len^{\rho_1}(v_3)=len^{\rho_2}(v_3)$ and $l(v_6)=len^{\rho_1}(v_6)=len^{\rho_2}(v_6)$. Then substituting this into our inequalities gives us that  $l(v_6)>l(v_3)>l(v_6)$ which is a contradiction and thus $\mathcal{G}$ is not a fixed length temporal interval graph.
Thus, this is a temporal interval graph that is not a fixed length temporal interval graph.
\end{proof}
\begin{proof}[Proof sketch]
    The temporal graph shown in \cref{fig:not-fixed-length} is a temporal interval graph (possible interval representations of its two snapshots are shown at the bottom of the figure). Applying \cref{lem:not fl} to $G_1$ and $G_2$ entails that any two representations $\rho_1$ and $\rho_2$ of $G_1$ and $G_2$ satisfy $len^{\rho_1}(v_6)<len^{\rho_1}(v_3)$ and $len^{\rho_2}(v_6)>len^{\rho_2}(v_3)$. Thus there can be no function $l: V(\mathcal{G}) \to \mathbb Q$ satisfying $l(v_i)=len^{\rho_1}(v_i)=len^{\rho_2}(v_i)$ for all vertices $v_i \in V(\mathcal{G})$.
\end{proof}

Now we show that order-preserving temporal interval graphs are a subset of fixed length temporal interval graphs.

\begin{lemma} \label{lem:OP in FL}
Every order-preserving temporal interval graph is a fixed length temporal interval graph.
\end{lemma}
\begin{proof}
    Let $\mathcal{G}$ be an arbitrary order-preserving temporal interval graph with vertices labelled $v_1,v_2,\ldots,v_n$, corresponding to their ordering.
For each $v_i$ let $l(v_i):=2^{n-i}$.  We claim that every snapshot has a representation with these lengths. To show this we consider an arbitrary snapshot $G_t$ of $\mathcal{G}$ and construct a fixed length interval representation $\rho$ such that $len^\rho(v_i)=l(v_i)$ for each vertex $v_i$.

We show by induction that, for every vertex $v_i$, there is a representation of $G_t$ on $v_i, \ldots, v_n$ with the lengths required.
Explicitly, we define our inductive hypothesis to be:
there is an interval representation $\rho$ of the subgraph of $G_t$ induced by $v_i,\ldots, v_n$ that
that agrees with $<_V$, has $len^\rho(v_j)=2^{n-j}$ for all $i\le j\le n$,
has distance greater than $\frac{1}{n}$ between two consecutive left-hand endpoints, and the intervals are all within the range $[2^n-2^{n-i+1}+\frac{i}{n}, 2^n]$.

First we show that this holds for $i=n$. Let $b_n=2^n$ and $a_n=2^n-1$, then $len^\rho(v_n)=1=2^0$ as required. The gaps between intervals are vacuously correct and $[2^n-1,2^n] \subseteq [2^n-2+\frac{n}{n},2^n]$ as required. This is our base case.

To show this holds inductively we assume the inductive hypothesis holds for $i+1$ and show that we can then build an appropriate representation for $i$. 
Assume that $\rho$ is a representation for $G_t$ on $v_{i+1}$ to $v_n$ with the properties given in the inductive hypothesis. We want to show that we can then add an interval of length $2^{n-i}$ to this representation to build a representation for $G_t$ on $v_i,\ldots, v_n$ with the required properties.

Note that, as $G_t$ is an order-preserving temporal interval graph with a known order $<_V$, we know that there exists some index $j$ with $i< j \leq n$ such that for all $i < k < j$ the vertex $v_k$ is adjacent to $v_i$ and for all $l \geq j$ the vertex $v_l$ is not adjacent to $v_i$.
As we know that in $\rho$ the left-hand endpoints agree with the ordering $<_V$ and that between any two left-hand endpoints there is a gap greater than $\frac{1}{n}$, we can
 set $b_i=a_j-\frac{1}{n}$ and $a_i=b_i-2^{n-i}$ for this index $j$.
 Then clearly the interval for $v_i$ intersects exactly the intervals of $v_{i+1}$ to $v_n$ to which it is adjacent, so this representation is a correct interval representation of $G_t$ on $v_i,\ldots, v_n$ with the lengths required.
 
 Next we show that this representation is order-preserving. Since $a_n=2^n-1$, and the representation is order-preserving, we know that $a_j\le 2^n-1$. Therefore, as $a_i=a_j-\frac{1}{n}-2^{n-i}$, 
 it follows that $a_i\leq 2^n-1-\frac{1}{n}-2^{n-i}<2^n-2^{n-i}+\frac{i+1}{n}-1$. 
 We know that $a_{i+1} \in [2^n-2^{n-i}+\frac{i+1}{n},2^n]$ so $a_i \leq 2^n-2^{n-i}+\frac{i+1}{n}-1$ gives us that $a_i<a_{i+1}$; since all intervals for $v_{i+1},\ldots,v_n$ agree with the ordering $<_V$, it follows that this also holds for $v_i,\ldots, v_n$. We have demonstrated that $a_i< a_{i+1}-1$, so there is a gap greater than $\frac{1}{n}$ between the left endpoints as required. 

Finally we show that this fits within the required range. 
By induction, the intervals representing $v_{i+1},\ldots,v_n$ are all within the range $[2^n-2^{n-i}+\frac{i+1}{n},2^n]$. By our construction, we know that $b_i<2^n$, and the total ordering of the vertices implies that the earliest possible value of $a_i$ is if $b_i=a_{i+1}-\frac{1}{n}$.
We know that $a_{i+1}\in[2^n-2^{n-i}+\frac{i+1}{n},2^n]$ so the smallest possible value of $b_i$ is $2^n-2^{n-i}+\frac{i+1}{n}-\frac{1}{n}=2^n-2^{n-i}+\frac{i}{n}$. The corresponding value of $a_i$ is $2^n-2^{n-i}-2^{n-i}+\frac{i}{n}=2^n-2^{n-i+1}+\frac{i}{n}$. Hence for all values of $b_i$ we have that $a_i \in [2^n-2^{n-i+1}+\frac{i}{n}, 2^n]$ so all the intervals are in the range required.

Thus, we can construct a representation for the subgraph induced by $v_i,\dots,v_n$ with all the required properties, and the result follows by induction. %
\end{proof}

To show this containment is strict we give an example of a temporal interval graph that is a unit temporal interval graph (and therefore fixed length) and not order-preserving.

\begin{figure}[ht]
    \centering
    \includegraphics[page=14, width=.8\linewidth]{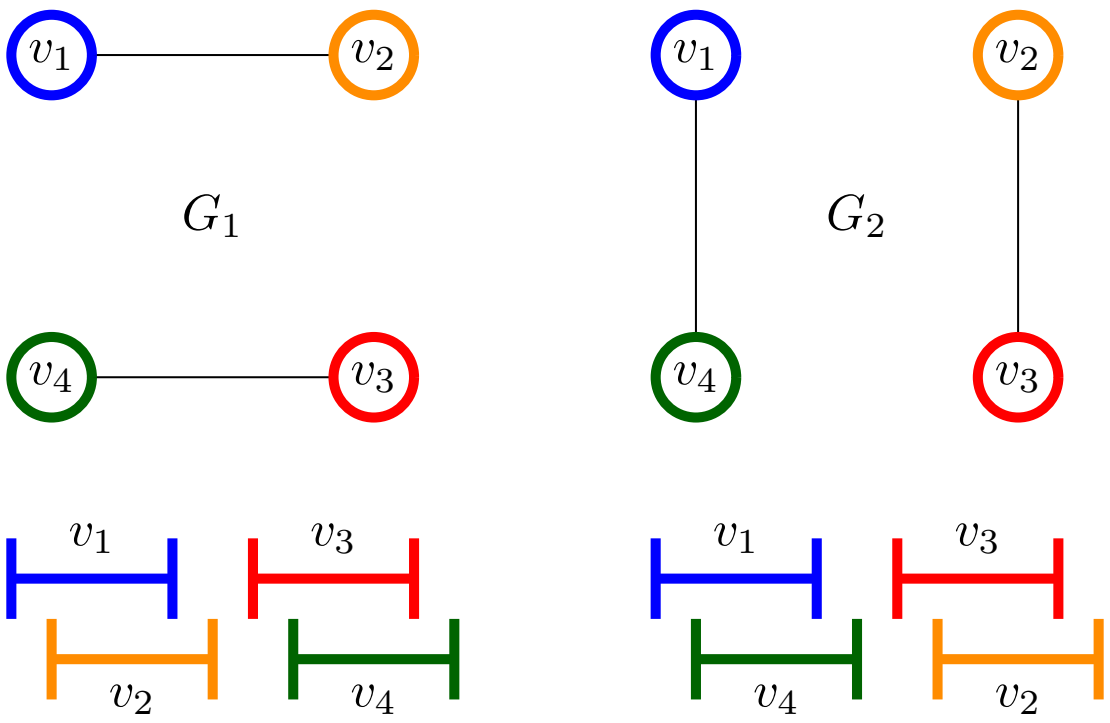}
    \caption{Top: snapshots $G_1,G_2$ of a unit temporal interval graph $\mathcal{G}$ which is not order-preserving. Bottom: unit interval representations of $G_1$ and $G_2$.}
    \label{fig:unit-not-order-preserving}
\end{figure}

\begin{lemmarep}[\(\star\)]
There exist unit temporal interval graphs that are not order-preserving. 
\end{lemmarep}
\begin{proof}
Let $\mathcal{G}$ be a temporal graph on four vertices $v_1$ to $v_4$ with two snapshots $G_1$ and $G_2$. Let the edges of $G_1$ and $G_2$ be called $E_1$ and $E_2$ respectively: let $E_1=\{v_1v_2,v_3v_4\}$ and $E_2=\{v_1v_4,v_2v_3\}$. These snapshots are shown in Figure~\ref{fig:unit-not-order-preserving}.
First, we show this is a unit temporal interval graph by building interval representations; one possible example is shown in Figure~\ref{fig:unit-not-order-preserving} (bottom). We give an explicit construction: let $\rho_1$ be defined by $\rho_1(v_1)=[0,1], \rho_1(v_2)=[0.5,1.5], \rho_1(v_3)=[2,3]$ and $\rho_1(v_4)=[2.5,3.5]$.  Observe that all the intervals are the same length and the only intersections are $v_1$ with $v_2$ and $v_3$ with $v_4$, exactly the adjacencies of the graph. Therefore $\rho_1$ is a unit interval representation of $G_1$.
Let $\rho_2$ be defined by $\rho_2(v_1)=[0,1], \rho_2(v_4)=[0.5,1.5], \rho_2(v_2)=[2,3]$ and $\rho_2(v_3)=[2.5,3.5]$. Observe that all the intervals are the same length and the only intersections are $v_1$ with $v_4$ and $v_2$ with $v_3$, exactly the adjacencies of the graph. Therefore $\rho_2$ is a unit interval representation of $G_2$.
The temporal graph $\mathcal{G}$ has unit interval representations for all time steps, exactly the requirement to be a unit temporal interval graph.

Assume $\mathcal{G}$ is an order-preserving temporal interval graph with total ordering $<_V$. 
We can assume without loss of generality that $v_1<_Vv_3$.
For any representation $\rho_1$ of $G_1$ we know that the interval representing $v_2$, $\rho_1(v_2)$, must intersect $\rho_1(v_1)$ and similarly $\rho_1(v_3)$ must intersect $\rho_1(v_4)$. 
These pairs of vertices are disconnected components in $G_1$ so the pairs of intervals are disjoint in $\rho_1$ and $v_1<_Vv_3$ therefore implies that $v_2 <_V v_4$ in the total order. For any representation $\rho_2$ of $G_2$ we have that $\rho_2(v_1)$ must intersect $\rho_2(v_4)$ and $\rho_2(v_2)$ must intersect $\rho_2(v_3)$. Again, these are disconnected components in $G_2$ so the pairs of intervals must be disjoint and $v_1<_Vv_3$ therefore implies that $v_4 <_V v_2$ which is a contradiction.
Hence, $\mathcal{G}$ is not an order-preserving temporal interval graph.
\end{proof}
\begin{proof}[Proof sketch]
 The temporal graph shown in \cref{fig:unit-not-order-preserving} is clearly a unit temporal interval graph. To show it is not order-preserving, consider any total ordering $<_V$ on $\{v_1, v_2, v_3, v_4\}$ and by symmetry assume $v_1 <_V v_3$. Now if $v_2 <_V v_4$ there is no representation of $G_2$ consistent with $<_V$, and if $v_4 <_V v_2$ there is no representation of $G_1$ consistent with $<_V$. Thus, $\mathcal{G}$ is not order-preserving.  
\end{proof}
We therefore know that unit temporal interval graphs are not a subset of order-preserving temporal interval graphs. To show that these classes are not comparable by containment we show that there are order-preserving temporal interval graphs that are not unit temporal interval graphs.

\begin{lemma}
There exist order-preserving temporal interval graphs that are not unit temporal interval graphs.
\end{lemma}
\begin{proof}
It is known that in the static case unit interval graphs are a strict subclass of interval graphs as they cannot have an induced $K_{1,3}$ \cite{bogart1999short}. Let $G$ be an interval graph that is not a unit interval graph (e.g. the claw $K_{1,3}$), and let $\mathcal{G}$ be a temporal graph with exactly one snapshot $G_1=G$. As $\mathcal{G}$ has only one snapshot it is trivially order-preserving for any order given by a representation of $G$. As $G$ is not a unit interval graph, clearly $\mathcal{G}$ is not a unit temporal interval graph.
\end{proof}

This gives us the relationships between all our current classes of temporal interval graphs. 
A static temporal interval graph has only one snapshot so the endpoints of its representation trivially respect the order given by that representation. Thus
 every static temporal interval graph is order-preserving, and therefore every static unit temporal interval graph is unit order-preserving. This builds our full containment classification.

Another natural restriction on the representations of temporal interval graphs is to require that all the intervals corresponding to a given vertex have the same start point across all snapshots: we call temporal interval graphs admitting such a representation \emph{fixed start temporal interval graphs}. It turns out these are exactly the order-preserving temporal interval graphs.

\begin{lemma} \label{lem:TIGr coincide}
    The classes of order-preserving temporal interval graphs and fixed start temporal interval graphs are equal.
\end{lemma}
\begin{proof}
    First we can see that every fixed start temporal interval graph is an order-preserving temporal interval graph by taking the order given by these fixed start points.
    
Now we show that every order-preserving temporal interval graph is a fixed start temporal interval graph. Let the vertices be labelled $v_1,\ldots,v_n$ corresponding to their ordering and let $\rho_1,\ldots, \rho_\Lambda$ be order-preserving representations of each snapshot $G_1$ to $G_\Lambda$.
 Then we claim for any snapshot $G_i$ where $i>1$ there is a corresponding interval representation with the left-hand endpoints $a_1^{\rho_1},\ldots, a_n^{\rho_1}$. 
 We will show this as a geometric transformation from the interval representation $\rho_i$ of $G_i$ and its corresponding left-hand endpoints  $a^{\rho_i}_1,..,a^{\rho_i}_n$. 
We consider this representation on the same line as the representation for time $1$ such that $a^{\rho_1}_1$ and $a^{\rho_i}_1$ are aligned. 
Then we align all other start points inductively. Assume $a^{\rho_i}_j$ is aligned with $a^{\rho_1}_j$ and denote the distance $a^{\rho_1}_{j+1}-a^{\rho_1}_j$ by $d$ and the number of right-hand endpoints between $a^{\rho_i}_{j}$ and $a^{\rho_i}_{j+1}$ by $k$.
Then, keeping the order of the right-hand endpoints between $a^{\rho_i}_{j}$ and $a^{\rho_i}_{j+1}$, we place each of these endpoint in the range $(a^{\rho_i}_{j},a^{\rho_i}_{j}+d)$ by assigning them in order from the left to right the placements $a^{\rho_i}_{j}+\frac{d}{k+1}, \ldots, a^{\rho_i}_{j}+\frac{kd}{k+1}$. Then as the order is not effected the adjacencies represented in this range are not effected. We can then set $a^{\rho_i}_{j+1}=a^{\rho_i}_{j}+d=a^{\rho_1}_{j+1}$ without affecting any adjacencies. This gives us a representation of $G_i$ such that for the vertices $v_1,\ldots, v_{i+1}$ the start points of the representation are equal to those of $\rho_1$, as required.

Repeating this for all times of the temporal graph gives a fixed start temporal interval graph. Hence fixed start temporal interval graphs are equivalent to order-preserving temporal interval graphs.
\end{proof}

We note that while every order-preserving temporal interval graph has fixed start representations by Lemma~\ref{lem:TIGr coincide} and fixed length representations by Lemma~\ref{lem:OP in FL} these representations only coincide when the temporal graph is the same at all times, as when every vertex has both fixed start points and fixed lengths the representation and hence the snapshot is completely fixed. 

Now we consider the computational complexity of recognising these classes of graphs. We know that recognition of static interval graphs can be done in linear time \cite{habib2000lex}; this allows recognition of general temporal interval graphs to be done in polynomial time by checking that each snapshot is an interval graph. Similarly, recognition of unit temporal interval graphs can be done in polynomial time because recognition of static unit interval graphs can be done in linear time \cite{de1995linear}.
Recognition of unit order-preserving temporal interval graphs has also been shown to be solvable in linear time \cite{fluschnik2020temporal}.
This means that for the considered classes the only open problems are recognition of order-preserving temporal interval graphs and of fixed length temporal interval graphs. All others are polynomial time solvable. We resolve one of these cases by showing that recognition of fixed length temporal interval graphs is NP-complete by a reduction from \textsc{Exactly $1$in$3$ SAT}. 

\begin{theoremrep} [\(\star\)]\label{thm:reduction}
    Recognition of fixed length temporal interval graphs is NP-complete.
\end{theoremrep} 
\begin{proof}
For containment in NP we see that an interval representation with fixed length intervals acts as a certificate, then this can clearly be used to verify that a temporal graph is in the class in polynomial time. This certificate can consist of $2n\Lambda$ rational endpoints so all adjacencies and lengths can be checked is polynomial time.

Now to show NP-hardness we give a reduction from exactly 1-in-3 SAT which asks: given a conjunctive normal form with three literals per clause is there a truth assignment to the variables such that exactly one literal per clause is true? This is known to be NP-complete \cite{schaefer1978complexity}.
    
Given a formula $\phi$ with variables $X$ we construct our temporal graph $\mathcal{G}$ as follows:
let the vertex set be $V=\{w_i|x_i\in X\} \cup \{s,u_1,u_2,v_1,v_2,o_1,o_2\}$.
    Then we construct snapshots where each has one significant component and all other vertices are part of a clique.
    Our first snapshot $G_1$ has vertex $s$ adjacent to $u_1,u_2,v_1$ and $v_2$ and $o_1$ and $o_2$ adjacent to $v_1$ and $v_2$ respectively. This is shown in Figure \ref{fig:tigrG1}.

    \begin{figure}[ht]
        \centering
        \includegraphics[width=0.3\linewidth,page=3]{dck-TIGr-ipefigs.pdf}
        \caption{Snapshot $G_1$} 
        \label{fig:tigrG1}
    \end{figure}

    Then for each clause $c_{l}=(x_i,x_j,x_k)\in\phi$ we construct five snapshots.
    Two snapshots $G_{c_l,1}$ and $G_{c_l,2}$, one with each of $u_1$ and $u_2$ as the centre of the claw $K_{1,3}$ with $w_i,w_j$ and $w_k$ as leaves. 
    Three snapshots $G_{c_l,3},G_{c_l,4}$ and $G_{c_l,5}$, one for each pair of $w_i,w_j,w_k$ where $o_1$ is adjacent to one of the pair and $o_2$ to the other and the pair and $s$ form a triangle.

An example of these five snapshots for the clause $c_1=(x_1,x_2,x_3)$ is shown in Figure \ref{fig:tigrG2to6}. 

    \begin{figure}[ht]
        \centering
        \includegraphics[width=\linewidth,page=4]{dck-TIGr-ipefigs.pdf}
        \caption{Snapshots $G_{c_1,1},G_{c_1,2},G_{c_1,3},G_{c_1,4}$ and $G_{c_1,5}$}
        \label{fig:tigrG2to6}
    \end{figure}

First we show that if the $1$in$3$ instance $\phi$ is satisfiable then $\mathcal{G}$ is a fixed length temporal interval graph.
Let $l:V \rightarrow\mathbb{Q}$ be defined as $l(s)=10$, $l(u_1)=l(u_2)=4$, $l(v_1)=l(v_2)=2$, $l(o_1)=l(o_2)=1$ and for all variables $x_i \in X$ let $l(w_i)=11$ if $x_i$ is false and $l(w_i)=2$ if $x_i$ is true. 
We will show that if $\phi$ is $1$in$3$ satisfiable then there is a representation $\rho$ for each snapshot such that $len^\rho(v)=l(v)$ for all $v\in V$.
 \begin{figure}[ht]
        \centering
        \includegraphics[width=\linewidth,page=5]{dck-TIGr-ipefigs.pdf}
        \caption{An interval representation of $G_1$.}
        \label{fig:G1interval}
\end{figure}
A possible interval representation for $G_1$ is shown in Figure~\ref{fig:G1interval}. Using these lengths we can then construct interval representations for the snapshots $G_{c_l,1}$ to $G_{c_l,5}$ for any clause $c_l=(x_i,x_j,x_k) \in \phi$. As the formula is $1$in$3$ satisfiable exactly one of the leaves in $G_{c_l,1}$ and $G_{c_l,2}$ has a corresponding interval of length $2$, this interval can be contained in the length $4$ intervals of $u_1$ and $u_2$. Hence $G_{c_l,1}$ and $G_{c_l,2}$ have interval representations with these lengths. An example of the interval representation for $G_{c_1,1}$ for the clause $c_1=(x_1,x_2,x_3)\in\phi$ is shown in Figure~\ref{fig:G2interval}.

 \begin{figure}[ht]
        \centering
        \includegraphics[page=6,width=\linewidth]{dck-TIGr-ipefigs.pdf}
        \caption{An interval representation of $G_{c_1,1}$}
        \label{fig:G2interval}
\end{figure}

As at least one of the variables in any pair is false there will be at least one interval with length $11$ in any of $G_{c_l,3},G_{c_l,4}$ and $G_{c_l,5}$. 
Therefore it is always possible to construct an interval representation where the the two variables overlap to form a length $12$ pair of intervals. 
This length $12$ pair can then completely contain the length $10$ interval representation of $s$ letting it intersect both variable intervals and leaving a length $1$ gap on each side. 
We then let the interval representations of the two $o_i$ vertices start in these gaps such that they meet only the $w_i$ interval required. 
This construction gives exactly the adjacencies required, hence there are interval representations for $G_{c_l,3},G_{c_l,4}$ and $G_{c_l,5}$ using the given interval lengths and $\mathcal{G}$ is a fixed length temporal interval graph.
Figure \ref{fig:G456intervals} shows examples of these interval representations for the clause $c_1=(x_1,x_2,x_3)\in\phi$ where $x_2$ is the true variable.
Therefore $l$ is a function such that for every snapshot there is a representation with lengths equal to $l$, this is exactly the requirement to be a fixed length temporal interval graph.

 \begin{figure}[ht]
        \centering
        \includegraphics[width=0.8\linewidth,page=7]{dck-TIGr-ipefigs.pdf}
        \caption{Fixed length interval representations where $x_2$ is the true variable.}
        \label{fig:G456intervals}
\end{figure}

Next we show that if $\mathcal{G}$ is a fixed length temporal interval graph then the $1$in$3$ instance $\phi$ is satisfiable. Let $l:V\rightarrow \mathbb{Q}$ be lengths of the fixed length temporal interval graph.
\begin{claim} \label{claim:tigrA} 
If $\mathcal{G}$ is a fixed length temporal interval graph then $l(u_1)+l(u_2)<l(s)$.   
\end{claim}
\begin{claimproof}
We apply Lemma~\ref{lem:not fl} to the set of vertices in the significant component of $G_1$, this tells us that for any representation $\rho$ of $G_1$, $len^\rho(s)>len^\rho(u_1 \cup u_2)$.  As $u_1$ and $u_2$ are not adjacent we have that $len^\rho(u_1\cup u_2)=len^\rho(u_1)+len^\rho(u_2)$ and therefore that $len^\rho(u_1)+len^\rho(u_2)< len^\rho(s)$. As $\mathcal{G}$ is a fixed length temporal interval graph we know that $len^\rho(v)=l(v)$ for all $v\in V$ and therefore that $l(u_1)+l(u_2)<l(s)$.
\end{claimproof}

\begin{claim}\label{claim:tigrSmallest}
    If $\mathcal{G}$ is a fixed length temporal interval graph and $(x_i, x_j,x_k)\in\phi$ then $\min\{l(w_i),l(w_j),l(w_k)\}<\frac{l(s)}{2}$. 
\end{claim}
\begin{claimproof}
    As $\mathcal{G}$ is a fixed length temporal interval graph we have from Claim \ref{claim:tigrA} that $l(u_1)+l(u_2)<l(s)$ so at least one must be less than $\frac{l(s)}{2}$. Without loss of generality we will let $l(u_1)<\frac{l(s)}{2}$. Then we consider the interval graph for the snapshot $G_{c_l,1}$, as each of $w_i,w_j$ and $w_k$ are adjacent to $u_1$ but not each other we have that one interval must be strictly contained in the interval for $u_1$, hence for any representation $\rho$ there must be an interval of length less than $len^\rho(u_1)=l(u_1)<\frac{l(s)}{2}$. That is that $\min\{len^\rho(w_i),len^\rho(w_j),len^\rho(w_k)\}<\frac{l(s)}{2}$. As $\mathcal{G}$ is a fixed length temporal interval graph we know that $len^\rho(v)=l(v)$ for all $v\in V$ and therefore that $\min\{l(w_i),l(w_j),l(w_k)\}<\frac{l(s)}{2}$.
\end{claimproof}
 
 \begin{claim} \label{claim:tigrBig}
     If $\mathcal{G}$ is a fixed length temporal interval graph and $(x_i,x_j,x_k)\in\phi$ then at least two of $w_i,w_j$ and $w_k$ must have interval representations of length greater than $\frac{l(s)}{2}$.
 \end{claim}
 \begin{claimproof}
We consider the snapshot $G_{c_l,3}$ and any representation $\rho$: the vertices $o_1,o_2$ and $s$ are all non-adjacent so must have disjoint intervals in $\rho$. As $w_i$ and $w_j$ are adjacent to $o_1$ and $o_2$ respectively, their interval representations must each include an endpoint of the interval $s$.
 As $o_1$ is not adjacent to $w_j$ and $o_2$ is not adjacent to $w_i$ their interval representations must contain different endpoints of the interval of $s$. As $w_i$ and $w_j$ are adjacent their interval representations intersect and we have that $len^\rho(w_i)+len^\rho(w_j)\geq len^\rho(w_i \cup w_j)>len^\rho(s)$ so at least one of them must have length greater than $\frac{len^\rho(s)}{2}$.
By repeating this argument for each of $G_{c_l,4}$ and $G_{c_l,5}$ we show that this holds for each pair of variables and therefore there must be an interval in each graph with length greater than $\frac{len^\rho(s)}{2}$, this means for each clause at least two of them must have length greater than $\frac{len^\rho(s)}{2}$. As $\mathcal{G}$ is a fixed length temporal interval graph we know that $len^\rho(s)=l(s)$ and therefore that at least two of $w_i$, $w_j$ and $w_k$ must have lengths given by the function $l$ greater that $\frac{l(s)}{2}$.
 \end{claimproof}
 
 Combining Claims \ref{claim:tigrSmallest} and \ref{claim:tigrBig} we have that exactly one of the intervals is shorter than $\frac{l(s)}{2}$ and two are longer. 
For each variable $x_i$ if the corresponding vertex $w_i$ has an interval with $l(w_i)> \frac{l(s)}{2}$ then $x_i$ is false, if $l(w_i)\leq \frac{l(s)}{2}$ then $x_i$ is true. If $\mathcal{G}$ is a fixed length temporal interval graph then exactly one variable in each clause has length less than $\frac{l(s)}{2}$ and $\phi$ is satisfiable.
\end{proof}
\begin{proof}[Proof sketch]
    Containment in NP is straightforward. To show hardness, we reduce from \textsc{1-in-3 SAT}, which is NP-complete \cite[Problem NP1 p. 217]{schaefer1978complexity}. 
    In this problem, an instance is a formula $\phi$ consisting of triples of variables in some set $X$, and $\phi$ is a yes-instance if there exists an assignment $a:X\to \{0,1\}$ such that, for each $(x,y,z)\in \phi$, the sum $a(x)+a(y)+a(z)=1$. 

    Given such a formula $\phi$ over the set $X$, we construct a temporal graph $\mathcal{G}$ with a ``variable vertex'' $w_i$ for each $x_i\in X$ and a set of seven helper vertices $\{s, u_1, u_2, v_1, v_2, o_1, o_2\}$. 
    The idea is that $s$ serves as a yardstick (and $u_1,u_2$ as half-yard-sticks) against which we can define ``small'' and ``large'' length assignments to variable vertices.
    We shall encode $\phi$ by constraints which any fixed-length function $l:V(\mathcal{G})\to \mathbb Q$ admitted by $\mathcal{G}$ must satisfy. 

    \begin{figure}[ht]
        \centering
        \includegraphics[page=10, width=.65\linewidth]{dck-TIGr-ipefigs.pdf}
        \caption{A snapshot forcing $l(s)>l(u_1)+l(u_2)$, and a possible interval realisation of it.}
        \label{fig:big-s-small-u}
    \end{figure}

    \begin{figure}[ht]
        \centering
        \includegraphics[width=0.9\linewidth, page=11]{dck-TIGr-ipefigs.pdf}
        \caption{Two snapshots which collectively force that at least one of $l(w_i), l(w_j),l(w_k)$ is small, and an interval realisation where $l(w_j)$ is small but $l(w_i)$ and $l(w_k)$ are large.}
        \label{fig:at-least-one-small}
    \end{figure}
    
    \begin{figure}[h!t]
        \centering
        \includegraphics[width=0.9\linewidth, page=12]{dck-TIGr-ipefigs.pdf}
        \caption{Three snapshots which collectively force that at most one of $l(w_i), l(w_j),l(w_k)$ is small, and interval realisations where $l(w_j)$ is small but $l(w_i)$ and $l(w_k)$ are large.}
        \label{fig:at-most-one-small}
    \end{figure}
    
    To begin, we include a snapshot $G_1$ (shown in \cref{fig:big-s-small-u}) which enforces that $l(s)>l(u_1)+l(u_2)$ by Lemma~\ref{lem:not fl}.
    For any $w_i,w_j,w_k$, the two snapshots shown in \cref{fig:at-least-one-small} force that \emph{at least} one of $l(w_i), l(w_j), l(w_k)$ is strictly smaller than both $l(u_1)$ and $l(u_2)$, and thus strictly smaller than $\frac{l(s)}{2}$. On the other hand, the three snapshots shown in \cref{fig:at-most-one-small}, force that \emph{at most} one of $l(w_i), l(w_j), l(w_k)$ is strictly smaller than $\frac{l(s)}{2}$. 
    By including these five snapshots for each triple $(x_i,x_j,x_k)\in \phi$
we enforce that in any representation exactly one of $l(w_i),l(w_j),l(w_k)$ is small. This concludes the construction. 

    If $\mathcal{G}$ admits some $l:V(\mathcal{G}) \to \mathbb Q$ as a fixed length function then the Boolean assignment $a$ defined by $a(x_i) = 1$ if $l(w_i) < \frac{l(s)}{2}$ and $a(x_i)=0$ otherwise is a satisfying assignment. 
    Conversely, we are able to show that if $\phi$ admits a satisfying assignment $a$, then $\mathcal{G}$ admits a fixed-length function $l$ with $l(s)=10$ and $l(w_i)=2+9(1-a(x_i))$ for all $x_i \in X$. Thus, $\mathcal{G}$ is a fixed-length temporal interval graph. 
\end{proof}

\section{Dominating Set}\label{Sect:DS}
In this section we give a full classification of the hardness of \textsc{Temporal Dominating Set} on our classes of interval graphs. We give a polynomial time algorithm to solve the problem on order-preserving temporal interval graphs, which shows \textsc{Temporal Dominating Set} is polynomial time solvable for all subclasses of order-preserving temporal interval graphs.
We then show that the problem is NP-hard on unit temporal interval graphs, and thus NP-hard on all superclasses of unit temporal interval graphs. First we state a formal definition of the problem \cite{HKMS26}. \newline

\noindent
\textsc{Temporal Dominating Set}\\
\textbf{Input:} Temporal graph $\mathcal{G}$ and integer $k$\\
\textbf{Question:} Is there a subset $D\subseteq V \times[\Lambda]$ with $|D| \leq k$ such that for every vertex $v$, there is a vertex-time pair $(u,t)\in D$ with either $u=v$ or $t \in \lambda(uv)$?\\

In \cite{HKMS26} it was shown that \textsc{Temporal Dominating Set} is NP-complete even when restricted to temporal graphs for which the underlying graph is a star. It is readily seen that such temporal graphs are fixed length temporal interval graphs, and thus the problem inherits NP-completeness on these instances.
We show, more strongly, that \textsc{Temporal Dominating Set} is NP-complete when the input is a unit temporal interval graph. 
On the tractability side, the results presented in \cite{HKMS26} are orthogonal to ours: theirs all require some restrictions on average degree and thus for example, do not deal with  the case where the input is a static clique. This is an element of all the classes we consider.

We introduce some concepts and notation used in this section. Let $N_{G_t}[v]$ denote the closed neighbourhood of $v$ at time $t$.  On an order-preserving temporal interval graph with total order $<_V$, for a given vertex-time pair $(v,t)$, we write \emph{left$(v,t)$} for the smallest vertex $u$ under $<_V$ in $N_{G_t}[v]$, i.e. for all other vertices $w\in N_{G_t}[v]$ we have \emph{left}$(v,t)<_Vw$. Similarly, \emph{right}$(v,t)$ is the largest vertex $u$ under $<_V$ such that $u \in N_{G_t}[v]$.
The dominating span of a vertex-time pair $(v,t)$ denoted \emph{dom-span}$(v,t)$ is all vertices between (and including) \emph{left}$(v,t)$ and \emph{right}$(v,t)$ in the total ordering: that is, the set of vertices $u\in V$ such that \emph{left}$(v,t)\leq_Vu\leq_V\textit{right}(v,t)$.

We emphasise that not every vertex in \emph{dom-span}$(v,t)$ is necessarily dominated by $(v,t)$, as a vertex $w$ with \emph{left}$(v,t)<_Vw<_Vv$ is not necessarily adjacent to $v$ at time $t$. However we show that everything in \emph{dom-span}$(v,t)$ is dominated by $\{(\textit{left}(v,t),t),(v,t)\}$.

\begin{lemma} \label{lem:dominating set of span}
Let $\mathcal{G}$ be an order-preserving temporal interval graph and let $p=(v,t)$ be a vertex-time pair in $\mathcal{G}$. Then $\textit{dom-span}(p)$ is dominated by $\{(\textit{left}(p),t),p\}$.
\end{lemma}
\begin{proof}
By definition, $\textit{right}(p)$ is dominated by $v$ at time $t$ so as $\mathcal{G}$ is an interval graph we know that $v$ is adjacent to any vertices in the total order between $v$ and $\textit{right}(p)$. Similarly, $\textit{left}(p)$ is dominated by $v$ at time $t$ so must be adjacent to all vertices in the total order between $\textit{left}(p)$ and $v$. Therefore, every vertex in $\textit{dom-span}(p)$ at time $t$ is one of: $v$, $\textit{left}(p)$, adjacent to $v$, or adjacent to $\textit{left}(p)$.
\end{proof}

For a given temporal dominating set $D$, the \emph{height} of a vertex $w$ with respect to $D$ is the number of pairs $p$ in $D$ such that $w\in\textit{dom-span}(p)$. The \emph{height} of the set $D$ is the maximum height of any vertex with respect to $D$.

\begin{lemma}\label{lem:height limit}
Let $\mathcal{G}$ be an order-preserving temporal interval graph and suppose that $D$ is a minimum temporal dominating set for $\mathcal{G}$. Then the height of $D$ is at most $4$.   
\end{lemma}
\begin{proof}
Let $\mathcal{G}$ be a temporal interval graph that respects the total order $<_V$ on its vertex set.
Suppose that $D$ is a minimum temporal dominating set with height at least $5$.  Let $w$ be a vertex with height $k \geq 5$ and let $Q=\{p_1, \dots,p_k \} \subseteq D$ be the set of pairs such that $w\in\textit{dom-span}(p_i)$. Let $p_l=(v_l,t_l) \in Q$ denote the pair with the smallest \emph{left}$(p_i)$ under the total ordering $<_V$ and let $p_r=(v_r,t_r)$ be the pair with the largest \emph{right}$(p_i)$. Define $D'$ to be the set $(D \setminus Q) \cup \{(\textit{left}(p_l),t_l),p_l,(\textit{left}(p_r),t_r),p_r\}$.  We claim that $D'$ is also a temporal dominating set for $\mathcal{G}$; this will be enough to give a contradiction, since $|D'| = |D| - k + 4 \leq |D| - 1$, contradicting minimality of $D$.

    Assume there is some vertex $x$ that is dominated by $Q$ but not by $D'$. By choice of $p_l$ and $p_r$ we know that \emph{left}$(p_l)<_Vx <_V$ \emph{right}$(p_r)$. 
By Lemma~\ref{lem:dominating set of span} we know that $\{(\textit{left}(p_l),t_l),p_l\}$ dominates $\textit{dom-span}(p_l)$ and that 
$\{(\textit{left}(p_r),t_r),p_r\}$ dominates $\textit{dom-span}(p_r)$. By construction, $w \in (\textit{dom-span}(p_l) \cap \textit{dom-span}(p_r))$; in particular $\textit{dom-span}(p_l)$ contains every vertex $u$ with $\textit{left}(p_l) \leq_V u \leq_V w$ hence $x$ cannot be in this interval. Similarly, $\textit{dom-span}(p_r)$ contains every vertex $u$ with $w \leq_V u \leq_V \textit{right}(p_r)$ so $x$ cannot be in this interval either. This contradicts \emph{left}$(p_l)<_Vx <_V$ \emph{right}$(p_r)$. %
Hence, any minimum temporal dominating set must have height less than $5$.
\end{proof}

We shall describe a polynomial-time algorithm for \textsc{Temporal Dominating Set} where we are given as part of the input an order $<_V$ and a representation respecting it. Our algorithm is a dynamic program over the ordered vertices, where at each vertex we consider which vertex-time pairs may be contributing to the height of the vertex. Lemma~\ref{lem:height limit} lets us bound the number of such pairs we need to consider at each vertex.  Let $\mathcal{G}$ be an order-preserving interval graph which respects the order $<_V$ where $v_1 <_V \dots <_V v_n$.

A \textit{state }at a vertex $v_i$ consists of a set $P$ of vertex-time pairs that contain $v_i$ in their dominating span, together with an integer $c \leq n$. 
Informally, $c$ keeps track of the minimum size of a set dominating $v_1,\ldots,v_n$ and containing $P$.

We call a state $(P,c)$ \textit{valid} at $v_i$ if there is a set $D \subseteq V \times[\Lambda]$ that dominates $v_1 ,\dots, v_i$ such that:
\begin{itemize}
    \item The height of $D$ is at most $4$,
    \item $P=\{p \in D: v_i \in\textit{dom-span}(p)\}$, and
    \item $c=|D\setminus P|$.
\end{itemize}
In this case we say the state is $(P,c)$ \textit{supported} by $D$. For a given set $P$ that appears in at least one valid state, we call the valid state $(P,c)$ where $c$ is minimum the \textit{minimum valid state for} $P$. First we consider these states at $v_1$.

\begin{lemma} \label{lem:DS v1}
    Let $\mathcal{G}$ be an order-preserving temporal interval graph with total ordering $<_V$. Then a state $(P,c)$ at $v_1$ is a minimum valid state if and only if:
    \begin{itemize}
        \item $1\le|P|\le4$,
        \item for all $p \in P$, $\textit{left}(p)=v_1$, and
        \item $c=0$.
    \end{itemize}
\end{lemma}
\begin{proof}
    Let $(P,c)$ be a minimum valid state
    and let $D$ be the set that supports it and dominates $v_1$.
    By validity of $(P,c)$, we have $P=\{p \in D: v_1 \in \textit{dom-span}(p)\}$. Since $v_1$ is the smallest vertex under $<_V$ we can see that $v_1 \in \textit{dom-span}(p)$ exactly when $v_1=\textit{left}(p)$. Hence for all $p \in P$, $\textit{left}(p)=v_1$ as required.
    As $P$ is exactly the pairs in $D$ with $v_1$ in their dominating spans, and by validity the height of $v_1$ with respect to $D$ is at most $4$, we know that $|P|\leq 4$. Similarly, as $v_1$ is dominated by at least one pair in $D$ and everything in $D$ that is adjacent to $v_1$ is in $P$ we know that $|P|\geq 1$. Combining these facts we have that $1\le|P|\le 4$, as required.
    Finally, we suppose that $c>0$ and therefore that $D\neq P$. Then there exists some $p \in D$ such that $v_1 \not \in \textit{dom-span}(p)$.  Thus $D \setminus \{p\}$ is a set that supports the state $(P,c-1)$ and this state would also be valid, contradicting minimality of $(P,c)$ as a valid state. Hence $c=0$ and all the lemma conditions hold.

Let $(P,c)$ be a state such that all the conditions hold. We claim it is supported by the set $P$. First we can see that $P$ is a dominating set of $v_1$ as it is non-empty so there is at least one $p\in P$ such that $\textit{left}(p)=v_1$; by definition this dominates $v_1$.
The size of $P$ is at most $4$ so the height of $P$ must also be at most $4$ as required.
As $v_1$ is the smallest vertex under $<_V$ for it to be in the dominating span of a pair $p$ it must be that $\textit{left}(p)=v_1$, therefore $P=\{p \in P: v_1 \in \textit{dom-span}(p)\}$ as required. 
Furthermore, as $P\setminus P$ is the empty set we have that $c=|P\setminus P|=|\emptyset|=0$ as required.
    Finally, we can see this is clearly minimal as any valid $c$ is the size of some set so 
    must always be a non-negative integer.%
\end{proof}

We now describe how our dynamic program iterates through the vertices. 
We first show that we have a method to find valid states at any vertex $v_i$ given the set of all minimum valid states at $v_{i-1}$. 
Intuitively we do this by considering all sets $P$ that are a part of a minimum valid state at $v_{i-1}$ and then from each $P$ we build a set of possible states that could be extensions of the same dominating set.
We do this by removing any vertex-time pair in $P$ that has a dominating span finishing at $v_{i-1}$ and considering all ways of adding pairs with dominating spans starting at $v_i$. By Lemma~\ref{lem:height limit} we only need to build sets of size at most $4$.
We update the counter $c$ to add all the pairs that we removed from the set. Finally we check that the state we have built is valid.

\begin{lemmarep}[\(\star\)]\label{lem:TDS step finding valid}
Let $v_i$ be a vertex and $P$ be a set of pairs such that: $|P|\le 4$; there is a $p\in P$ that dominates $v_i$; and, for all $p \in P$, $v_i \in\textit{dom-span}(p)$. Suppose further that there is a non-negative integer $c \leq n$ and a %
minimum valid state $(P',c')$ at $v_{i-1}$ such that: 
    \begin{itemize} 
        \item for all $p \in P \setminus P'$, \textit{left}$(p)=v_i$;
        \item for all $p\in P' \setminus P$, \textit{right}$(p)=v_{i-1}$; and
        \item $c=c'+| P' \setminus P|$.
    \end{itemize}
Then $(P,c)$ is a valid state at $v_i$.
\end{lemmarep}
\begin{proof}
Let $(P',c')$ be a minimum valid state at $v_{i-1}$ supported by a set $D$ that satisfies the lemma statement.
Let $Q=\{p \in P:\textit{left}(p)=v_i\}$. We claim $D \cup Q$ is a dominating set of $v_1, \dots, v_i$ that supports $(P,c)$.
First, note that $D$, and hence $D \cup Q$, dominates $v_1,\dots, v_{i-1}$.  We know that there is a pair $p\in P$ that dominates $v_i$; if $p \in Q$ then $D \cup Q$ is clearly a dominating set.
If $p \notin Q$ then we claim it must be in $D$. Suppose this is not the case. Then as $p \notin D$, clearly $p \not \in P'$ as $P' \subseteq D$.  However, by assumption we know that for all $p \in P \setminus P'$  we must have $\textit{left}(p)=v_i$. This implies that $p \in Q$, and so we must have $p \in D$ for any $p \notin Q$. Hence, $p \in D$ and $D \cup Q$ is a dominating set.

Next, we want to show that $P=\{p\in D\cup Q: v_i \in \textit{dom-span}(p)\}$. By definition we know that for all $p\in P$ we have $v_i\in \textit{dom-span}(p)$. Suppose there is some $p \in D \setminus P$ with $v_i \in \textit{dom-span}(p)$.
If $v_i \le_V\textit{left}(p)$ then $D \setminus \{p\}$ is still a dominating set that supports $(P',c'-1)$, so $(P',c')$ is not a minimum valid state. 
Therefore, we know that any such $p$ must have $\textit{left}(p)<_Vv_i$; that is $\textit{left}(p)\le_Vv_{i-1}$ and $v_{i-1}\in \textit{dom-span}(p)$ so $p \in P'$. 
We then have that $p \in P'\setminus P$, and so by the lemma conditions, we have that $\textit{right}(p)=v_{i-1}$, and $v_i$ is not in the dominating span of $p$, a contradiction. We conclude that the set $\{p:v_i\in \textit{dom-span}(p)\}$ is exactly $P$.

Now we consider the height of $D \cup Q$. We know that $|P|\le 4$ and that $P=\{p\in D\cup Q: v_i \in \textit{dom-span}(p)\}$ so the height of $v_i$ is at most $4$.
Suppose there is some vertex $v <_V v_i$ with height greater than $4$. 
From the validity of $(P',C')$, we know that the height of $D$ is at most $4$, so $v$ must be in the dominating span of some $p \in P \setminus D$ and $\textit{left}(p)\le_Vv\le \textit{right}(p)$.
As $P' \subseteq D$, we have that $p \in P \setminus P'$. By the lemma assumptions this means $\textit{left}(p)=v_i$ so $v_i \leq v$ which is a contradiction and there must be no such vertex. Therefore the height of $D \cup Q$ is at most $4$ as required.

Finally, we consider $c$. We know that $c'=|D\setminus P'|$ and $c=c'+|P' \setminus P|$; combining these gives us that $c=|D \setminus P'|+|P' \setminus P|= |D|-|P'|+|P'|-|P \cup P'| =|D|-|P \cap P'|$. We know that the set $Q$ is exactly the set $P \setminus P'$, therefore $|Q|= |P|-|P \cap P'|$. Rearranging this gives us $|P \cap P'|=|P|-|Q|$, which we can substitute into our equation for $c$. 
Hence, $c=|D|-(|P|-|Q|)=|D|+|Q|-|P|$.
We have shown earlier that for any minimum valid state at $v_{i-1}$ supported by $D$ we have that $\textit{left}(p)\le_Vv_{i-1}$ for all $p \in D$, hence $Q \cap D= \emptyset$.
Then, we know that $|D|+|Q|=|D \cup Q|$ so $c=|D\cup Q|-|P|$. Similarly, as $P \subseteq D \cup Q$, we know that $|D\cup Q|-|P|= |(D \cup Q) \setminus P|$. Therefore, $c=|(D \cup Q) \setminus P|$ as required. Thus, $(P,c)$ is a valid state supported by $D \cup Q$.   
\end{proof}

This lets us find a set of valid states for the vertex $v_i$. We now show that this set includes every minimum valid state at $v_i$.

\begin{lemma} \label{lem:TDS-step all min found}
If there is a minimum valid state $(P,c)$ at $v_i$ 
then there is a minimum valid state $(P',c')$ at $v_{i-1}$ such that: 
    \begin{itemize} 
        \item for all $p \in P \setminus P'$, \textit{left}$(p)=v_i$;
        \item for all $p\in P' \setminus P$, \textit{right}$(p)=v_{i-1}$; and
        \item $c=c'+| P' \setminus P|$.
    \end{itemize}
\end{lemma}
\begin{proof}
Let $(P,c)$ be a minimum valid state and let $D$ be a set that supports $(P,c)$ and dominates $v_1,\dots, v_i$. $D$ then also dominates $v_1,\dots, v_{i-1}$. 
Let $P'=\{p \in D: v_{i-1}\in \textit{dom-span}(p)\}$, and let $c'=c-|P'\setminus P|$. We claim $(P',c')$ is a minimum valid state with the conditions required. 
We begin by showing that these conditions are met.
First, we can clearly see that $c=c'+| P' \setminus P|$ as required.
Next we consider $p\in P \setminus P'$; by validity of $P$ we have that $v_i \in \textit{dom-span}(p)$ and by definition of $P'$ we know that $v_{i-1} \notin \textit{dom-span}(p)$. 
By definition of the dominating span, we can see $\textit{left}(p)\leq_Vv_i \leq_V \textit{right}(p)$. Hence, as $v_{i-1}<_Vv_i$, we know that $v_{i-1}<_V \textit{right}(p)$. So $v_{i-1} \notin \textit{dom-span}(p)$ implies that $v_{i-1}<_V \textit{left}(p)$, and therefore that $\textit{left}(p)=v_i$ as required.
Now we consider $p\in P' \setminus P$.
Similarly $v_{i-1} \in \textit{dom-span}(p)$ and $v_{i} \notin \textit{dom-span}(p)$. Hence, we have that $\textit{left}(p)\leq_Vv_{i-1} \leq_V \textit{right}(p)<_Vv_i$ and therefore that $\textit{right}(p)=v_{i-1}$ as required.

Now we show validity. Let $Q=\{p \in P:\textit{left}(p)=v_i\}$. We claim $D\setminus Q$ supports $(P',c')$. Observe that no pair in $Q$ dominates anything before $v_i$ and hence $D\setminus Q$ dominates $v_1 ,\dots, v_{i-1}$. As $D\setminus Q$ is a subset of $D$, the height of $D\setminus Q$ must also be at most $4$ as required. 
By definition, $P'=\{p \in D: v_{i-1}\in \textit{dom-span}(p)\}$ and, for all $p \in Q$, $v_{i-1}<_V\textit{left}(p)$.
So $v_{i-1}$ is not in the dominating span of any pair in $Q$, and hence $\{p \in D \setminus Q: v_{i-1}\in \textit{dom-span}(p)\}=\{p \in D: v_{i-1}\in \textit{dom-span}(p)\}=P'$ as required.
Finally, we note that, since $D$ supports $(P,c)$, we have $|D\setminus P|=c$ and moreover by definition $c'= c -|P'\setminus P|$, so $c'= |D\setminus P|-|P'\setminus P|= |D|-|P|-(|P'|-|P' \cap P|)$.
Rearranging this gives us that $c'=|D|-(|P|-|P' \cap P|)-|P'|=|D|-|P'|-(|P|-|P'\cap P|)=|D\setminus P'| - |Q|$. Then since  definitionally $P'$ and $Q$ are disjoint we get $c'=|(D\setminus P') \setminus Q|=|(D \setminus Q) \setminus P'|$ as required. Therefore, $(P',c')$ is a valid state.

To see that $(P',c')$ is minimum we first we show that, for any minimum valid state $(P',c')$ at $v_{i-1}$ supported by some set $D'$, we have that $\textit{left}(p)\leq_V v_{i-1}$ for all $p\in D'$. 
Suppose this is not true and there is some $p'\in D'$ such that $\textit{left}(p')>_Vv_{i-1}$. Then we claim $D' \setminus\{p'\}$ supports $(P',c'-1)$ and therefore that $(P',c')$ is not minimum.
First note that $(D' \setminus\{p'\})\subset D'$, so the height is at most the height of $D'$, which is at most $4$ by Lemma~\ref{lem:height limit}. 
Next, we know that $P'=\{p\in D': v_{i-1} \in \textit{dom-span}(p)\}$.
As $\textit{left}(p')>_Vv_{i-1}$ we know that $v_{i-1} \not \in \textit{dom-span}(p')$ so $p' \not \in P'$ and hence $P'=\{p\in( D' \setminus \{p'\}): v_{i-1} \in \textit{dom-span}(p)\}$ as required.
Finally we know that $|D'\setminus \{p'\}|=|D'|-1$ and have shown that $p' \not \in P'$ so we can see that $c'-1=|D'\setminus P'|-1=|(D'\setminus \{p'\})\setminus P'|$ as required. Thus, $D' \setminus\{p'\}$ supports a valid state $(P',c'-1)$, contradicting $(P',c')$ being a minimum valid state.

Finally, we show $(P',c')$ is a minimum valid state. To do this suppose there is some minimum valid state $(P',b')$ with $b'<c'$ supported by some set $D^b$. 
We claim $D^b \cup Q$ is a set that supports $(P,b)$ for some $b$. 
We know that $D^b$ dominates $v_1,\ldots, v_{i-1}$ and $v_{i}$ is dominated by either $Q$ or $P \cap P'$ which is a subset of $D^b$, therefore $D^b \cup Q$ dominates $v_1,\ldots, v_i$ as required. 

As $P= ( P' \cap P)\cup Q$, clearly $P \subseteq D^b \cup Q$, so $P \subseteq \{p \in D^b \cup Q: v_i \in\textit{dom-span}(p)\}$.
Let $p \in D^b \cup Q$ with $v_i \in \textit{dom-span}(p)$ and suppose $p \not \in P$. Then $p \not \in Q$ so from our above argument we know that $\textit{left}(p)\leq  v_{i-1}$. Hence, $v_{i-1} \in \textit{dom-span}(p)$ and $p \in P'$. As $p \in P' \setminus P$ we have shown that $\textit{right}(p)=v_{i-1}$, so $v_i$ is not in the dominating span of $p$ which is a contradiction. Hence, $P=\{p \in D^b \cup Q: v_i \in\textit{dom-span}(p)\}$.

We now consider the height of $D^b \cup Q$.  We know that $P=\{p \in D^b \cup Q: v_i \in\textit{dom-span}(p)\}$ so the height of $v_i$ is at most $4$. 
For any vertex $v_j<_Vv_i$, we know by definition of $Q$ that $v_j$ is not in the dominating span of any pair in $Q$ and therefore is only in the dominating span of pairs in $D^b$. Since $D^b$ has height at most $4$, all vertices $v_1,\ldots v_{i-1}$ also have height at most $4$. 
Furthermore, as $D^b$ supports a minimum valid state we know from our earlier argument that $\textit{left}(p)\le_Vv_{i-1}$ for all $p\in D^b$, so $v_i$ having height at most $4$ implies all vertices $v_{i+1},\ldots,v_n$ also have height at most $4$.
Hence, $D^b \cup Q$ has height at most $4$.
We let $b=|(D^b \cup Q) \setminus P|$. Then we have all requirements for $D^b \cup Q$ to support $(P,b)$.

Now we show that this validity causes a contradiction. As $D^b \cap Q=\emptyset$ and $P\subseteq D \cup Q$, we can use $b=|(D^b \cup Q) \setminus P|$ to see that $b=|D^b|+|Q|-|P|$. 
By validity of $(P',b')$, we know that $b'=|D^b \setminus P'|$ and $P' \subseteq D^b$, combining these we have that $b'=|D^b|-|P'|$, or $|D^b|=b'+|P'|$.
By substitution this tells us that $b=b'+|P'|+|Q|-|P|$.
As $Q=P \setminus P'$ we know that $|Q|=|P|-|P \cap P'|$ and we can substitute this into our equation for $b$ to give $b=b'+|P'|+|P|-|P \cap P'|-|P|=b'+|P'|-|P \cap P'|$. Then using the fact that $b'<c'$ gives us that $b<c'+|P'|-|P \cap P'|=c'+|P'\setminus P|$. By the conditions of the lemma we know that $c'+|P' \setminus P|=c$ and hence we have that $b<c$, contradicting the choice of minimum valid state $(P,c)$. Therefore, $(P',c')$ must be a minimum valid state.
\end{proof}

Now we consider how to find the size of a minimum dominating set given the set of minimum valid states at the last vertex.
\begin{lemma}\label{lem:TDS vn}
Let $\mathcal{G}$ be an order-preserving temporal interval graph with total order $<_V$ and let $v_n$ be the largest vertex under $<_V$. If $S$ is the set of all minimum valid states at $v_n$ then $\min_{(P,c)\in S}(|P|+c)$ is the size of a minimum temporal dominating set of $\mathcal{G}$.
\end{lemma}
\begin{proof}
First we show that $\min_{(P,c) \in S}(|P|+c)\geq k$ where $k$ is the size of a minimum dominating set. 
To see this we consider any valid state $(P,c)\in S$. As it is valid it is supported by some temporal dominating set $D$ with $P \subseteq D$ and $c=|D\setminus P|$; combining these gives us that $c=|D|-|P|$, which implies $|D|=|P|+c$. Thus, for any valid state $(P,c)$ there is a dominating set of size equal to $|P|+c$ so the size of a minimum dominating set is at most the smallest of these values.

For the opposite direction, we let $D$ be a minimum temporal dominating set and let $|D|=k$. 
Let $P=\{p\in D: \textit{right}(p)=v_n\}$ and $c=k-|P|$.
We claim that $(P,c)$ is a minimum valid state supported by $D$.
By definition $D$ dominates $v_1,\ldots,v_n$ and by Lemma~\ref{lem:height limit} we know that the height of $D$ must be at most $4$.
We know that $P$ is non-empty because $v_n$ must be dominated by some vertex-time pair in $D$. As $v_n$ is the largest vertex under $<_V$ we have that $v_n \in \textit{dom-span}(p)$ if and only if $v_n=\textit{right}(p)$, thus $P=\{p\in D: \textit{right}(p)=v_n\}=\{p\in D: v_n \in \textit{dom-span}(p)\}$.
By choice of $k$ we have that $c=|D|-|P|$ and as $P \subseteq D$ this gives us that $c=|D\setminus P|$.
These are exactly the conditions for $(P,c)$ to be a valid state supported by $D$.
Now suppose that $(P,c)$ is not a minimum valid state for $P$. Then there is some $c'$ such that $c'<c$ and $(P,c')$ supported by some set $D'$ is a valid state. By validity of this state we must have that $c'=|D'\setminus P|$. As $D'$ supports the state we know that $P=\{p \in D': v_n \in \textit{dom-span}(p)\}$ and hence that $P \subseteq D'$ so $|D'\setminus P|=|D'|-|P|$. Therefore, we have that $c'=|D'|-|P|$ and $c'<c=k-|P|$ so $|D'|-|P|<k-|P|$ and $|D'|<k$ which contradicts $D$ being minimum. Thus, $(P,c)$ is a valid minimum state supported by $D$.

Therefore, we know that any minimum dominating set supports some $(P,c)\in S$ and has size $|P|+c$ so $\min_{(P,c) \in S}(|P|+c)= k$. 
\end{proof}

We now have everything we need to solve \textsc{Temporal Dominating Set} polynomially.

\begin{theorem}\label{Thm:TDS on OP}
    \textsc{Temporal Dominating Set} is polynomial time solvable on order-preserving temporal interval graphs, provided that a representation respecting an order $<_V$ on the vertices of the input graph is given.
\end{theorem}

\begin{proof}
Given an instance $(\mathcal{G},k)$ of \textsc{Temporal Dominating Set} where $\mathcal{G}$ is an order-preserving temporal interval graph with total ordering $<_V$, let the vertices be labelled $v_1, \ldots,v_n$ corresponding to this ordering.
We use a dynamic program over the vertices to determine if it is a yes instance by computing the set of minimum valid states at each vertex from $v_1$ to $v_n$.
We note that the maximum number of minimum valid states at each vertex is $(n\Lambda)^4$ as by Lemma~\ref{lem:height limit}, in each such state $(P,c)$, $P$ consists of at most four vertex-time pairs.

We begin with a preprocessing step.  For each vertex-time pair $(v,t)$ we find the earliest and latest members of the closed neighbourhood $N_{G_t}[v]$ in the ordering, namely \emph{left}$(v,t)$ and \emph{right}$(v,t)$.  Doing this for all pairs takes time $\mathcal{O}(n^2\Lambda)$.  The purpose of this preprocessing is that it will allow us to check in constant time for any vertex $u$ and pair $(v,t)$ whether $u \in$\emph{dom-span}$(v,t)$, by looking up whether \emph{left}$(v,t)\leq u \leq\textit{right}(v,t)$ holds. %

By Lemma~\ref{lem:DS v1} any state $(P,0)$ with $P$ a set of pairs such that $1\le |P| \le 4$ and for all $p\in P$, $v_1=\textit{left}(p)$ is a minimum valid state. We can find all such states in time $\mathcal{O}((n\Lambda)^4)$.

Then by applying Lemma~\ref{lem:TDS step finding valid} we can find a set valid states at $v_i$ from the minimum valid states at $v_{i-1}$ by checking the conditions, and by Lemma~\ref{lem:TDS-step all min found} we know that this set contains all the minimum valid states at $v_i$. 

For any minimum valid state $(P',c')$ of $v_{i-1}$ we can then build all states of $v_i$ that agree with $(P',c')$. 
First we find the set of pairs $p \in P'$ that have $\textit{right}(p)=v_{i-1}$, we call this set $R$. The size of $P'$ is at most four, so we can check all pairs in $P'$ in constant time.
 Then keeping the pairs in $P'\setminus R$, which do not have this property, we build the set $P$ by adding pairs that have $\textit{left}(p)=v_i$ to build a set of size between $1$ and $4$. 
For each such candidate set we check if there is a pair that dominates $v_i$ and if not we discard this set. Then we let $c=c'+|R|$ for each remaining set to give the valid state. We have added at most $4$ vertex-time pairs so building all states for $v_i$ corresponding to a given state at $v_{i-1}$ takes time at most $\mathcal{O}((n\Lambda)^4)$.
There are at most $(n\Lambda)^4$ minimum valid states at vertex $v_{i-1}$ so to build all valid states at vertex $v_i$ takes time $\mathcal{O}((n\Lambda)^8)$.

Then for each set $P$ with at least one valid state $(P,c)$ we find the minimum such $c$; we know that $c$ is between $0$ and $n$ so this can be done in time $\mathcal{O}(n)$ for each set $P$. There are at most $(n\Lambda)^4$ such sets $P$ so this takes time $\mathcal{O}(n^5\Lambda^4)$. We do these steps for each vertex so we have the set of minimum valid states for $v_n$ in time $\mathcal{O}(n((n\Lambda)^8+n^5\Lambda^4))=\mathcal{O}(n^9\Lambda^8)$.

Finally, when we have the set of minimum valid states at $v_n$, by Lemma~\ref{lem:TDS vn} we know that the size of a minimum dominating set is exactly $\min_{(P,c)\in S}(|P|+c)$ where $S$ is this set of minimum valid states. Therefore, if this value is at most $k$ we have a yes-instance. For each minimum valid state $(P,c)$ we can calculate $|P|+c$ in constant time, so to find the minimum across all states takes time $\mathcal{O}((n\Lambda)^4)$.

Hence, we can determine if $(\mathcal{G},k)$ is a yes-instance in time $\mathcal{O}(n^2\Lambda+(n\Lambda)^4+n^9\Lambda^8+(n\Lambda)^4)= \mathcal{O}(n^9\Lambda^8)$ and \textsc{Temporal Dominating Set} can be solved in polynomial time.
\end{proof}

As \textsc{Temporal Dominating Set} can be solved efficiently on any order-preserving temporal interval graph provided the representation it can also be solved efficiently on static interval graphs, unit static interval graphs and unit order-preserving temporal interval graphs as these are all also order-preserving. Furthermore, for all of these strict subclasses of order-preserving temporal interval graphs we can find an order-preserving representation in polynomial time.
To complement this result we show that \textsc{Temporal Dominating Set} is hard on our remaining classes of temporal interval graph by showing it is hard to solve on unit temporal interval graphs.
This is done by a reduction from the static version of the problem.

\begin{theoremrep}[\(\star\)]
    \textsc{Temporal Dominating Set} is NP-hard on unit temporal interval graphs.
\end{theoremrep}
\begin{proof}
    We show this by a reduction from Dominating Set on static graphs which is known to be NP-hard~\cite{garey2002computers}.
    Given a static graph $G=(V,E)$ we construct our temporal graph with the same vertex set as follows: for each vertex $v_i \in V$ we build a snapshot $G_i$ where the vertices in the closed neighbourhood of $v_i$, that is $N[v_i]$, form a clique and all other vertices are isolated.
    For each $G_i$ we build an interval representation with all vertices represented by length one intervals by letting all intervals representing vertices in $N[v_i]$ start in the interval $(0,1)$ and all other vertices be represented by disjoint intervals.
    Therefore $\mathcal{G}$ is a unit temporal interval graph.
    
We claim there is a dominating set of size $k$ for $G$ if and only if there is a temporal dominating set of size $k$ for $\mathcal{G}$.
First, we can see that if $S$ is a size $k$ dominating set of $G$, then the set $X=\{(v_i,i): v_i \in S\}$ is a size $k$ dominating set of $\mathcal{G}$. From the static dominating set we know that every vertex is adjacent to some $v_i\in S$ and at time $i$ by construction $v_i$ has all the adjacencies that it has in the static graph, therefore every vertex is adjacent to some $(v_i,i) \in X$ and it is a temporal dominating set of size $k$.

Similarly, to show the converse we let $S$ be a size $k$ temporal dominating set of $\mathcal{G}$, then we build a static dominating set from the set $S$:
for each $(v_j,i)\in S$ we take $v_i$ if $(v_j,i)$ is part of the clique in $G_i$ and $v_j$ if it is isolated: that is
$X=\{v_i: \exists (v_j,i) \in S \text{ with } i \in \lambda(v_iv_j)\} \cup \{v_j: \exists  (v_j,i) \in S \text{ with } i \notin \lambda(v_iv_j)\}$.
By construction $|X| \leq |S|=k$.
We claim that $X$ dominates all vertices in the static graph $G$ by considering an arbitrary vertex $v_l$. 
First, if $v_l$ is isolated in $G$ then by construction it is isolated in $\mathcal{G}$ and hence for some time $i$ the pair $(v_l,i)$ must be in the dominating set $S$ and, as it is isolated, we know that $i \notin \lambda (v_lv_i)$ so by the construction of $X$ this gives us that $v_l \in X$ and it dominates itself in $G$.
Now we can assume that $v_l$ is not isolated and not dominated by an isolated pair in $\mathcal{G}$. Let $(v_j,i)$ be the vertex-time pair in $S$ that dominates $v_l$, if $i=l$ then this pair is the necessary $(v_j,l)\in S$ with $l \in \lambda(v_jv_l)$ for $v_l$ to be in $X$ and hence $v_l$ dominates itself in $G$.
If $l \neq i$ then by construction of $\mathcal{G}$ the pair $(v_j,i) \in S$ is not isolated so must have $i \in \lambda(v_jv_i)$, the necessary requirement for $v_i$ to be in $X$. As $v_l$ is dominated at time $i$ by construction it is adjacent to $v_i$ in $G$, hence $v_i \in X$ dominates $v_l$.
 Hence this is a dominating set of $G$ with size at most $k$.
\end{proof}

\section{Feedback Vertex Set} \label{Sect:FVS}
In this section we give a full classification of the hardness of \textsc{Non-Strict Temporal Feedback Vertex Set} on our classes of graphs. To do this we give a polynomial time algorithm to solve the problem on order-preserving temporal interval graphs, implying that it is polynomial-time solvable for all subclasses of order-preserving temporal interval graphs.
We then show that the problem is NP-hard on unit temporal interval graphs and thus NP-hard on all superclasses of unit temporal interval graphs. 

A feedback vertex set is a set of vertices such that every cycle in the graph contains at least one vertex in the set. There are (at least) four natural ways to define a temporal version of the problem, depending on whether we delete underlying vertices or vertex-time pairs and whether the goal is to destroy all strict or non-strict temporal cycles.  Here we consider the version of the problem in which we delete underlying vertices to destroy all non-strict cycles, as this seems particularly amenable to exploiting the structural properties of temporal interval graphs; we leave consideration of the other variants as future work.  
Previous work \cite{haag2019feedback} has defined this problem, but focussed mainly on a version where edges are removed rather than vertices. 
A non-strict temporal cycle is a sequence of vertices and times $(v_1,t_1,\ldots,v_q,t_q,v_{q+1}=v_1)$ such that, for each $i\in[q]$, $v_iv_{i+1}$ is an edge, $t_i\in\lambda(v_iv_{i+1})$ and $t_i\le t_{i+1}$.
\newline

\noindent
\textsc{Non-Strict Temporal Feedback Vertex Set}\\
\textbf{Input:} Temporal Graph $\mathcal{G}$ and integer $k$\\
\textbf{Question:} 
Is there a subset $X \subseteq V$ with $|X|\le k$ such that every non-strict temporal cycle visits a vertex in $X$?
\\

To show this problem can be solved efficiently we use the following result about order-preserving temporal interval graphs.

\begin{lemma}[\cite{hermelin2023temporal}]\label{lem: OP interval union}
    Let $G_1$ and $G_2$ be interval graphs that agree on the vertex ordering $<_V$. The union $G=G_1 \cup G_2$ is an interval graph that agrees on $<_V$.
\end{lemma} 

Applying this lemma and using the structural properties of order-preserving temporal interval graphs gives us the following result.

\begin{lemma} \label{lem:FVS OP-TIGr}
For an order-preserving temporal interval graph $\mathcal{G}$ with underlying graph $G_\downarrow$,
any subset of vertices is a feedback vertex set in $G_\downarrow$ if and only if it is a temporal feedback vertex set in $\mathcal{G}$.
\end{lemma}
\begin{proof}
Let $\mathcal{G}$ be an order-preserving temporal interval graph and let $S$ be a  feedback vertex set for the underlying graph $G_\downarrow$, i.e. $S$ is a set of vertices such that all cycles from the underlying graph contain a vertex in $S$. 
First, we see that any feedback vertex set in the underlying graph is a temporal feedback vertex set. This can be seen as every temporal cycle is clearly a cycle in the underlying graph which must contain a vertex in $S$. Hence $S$ breaks all temporal cycles.

Next, we want to show that any temporal feedback vertex set must also be a feedback vertex set in the underlying graph. 
Let $X$ be a temporal feedback vertex set. Suppose for a contradiction that there is some cycle in the underlying graph that does not contain any vertex of $X$.  From Lemma~\ref{lem: OP interval union} we know the underlying graph is an interval graph, and by the chordal property of interval graphs we know that breaking all triangles is exactly the requirement to break all cycles in an interval graph, so we may assume without loss of generality that there is a triangle $u,v,w$ in the underlying graph with $\{u,v,w\} \cap X = \emptyset$.  We know there must exist times $t_1$, $t_2$ and $t_3$ such that $t_1\in \lambda(uv)$, $t_2\in \lambda(vw)$ and $t_3 \in \lambda(uw)$. Without loss of generality (we can relabel the vertices accordingly) we can assume $t_1 \leq t_2 \leq t_3$; then $(uv,t_1),(vw,t_2),(wu,t_3)$ is a non-strict temporal cycle, contradicting the fact that $X$ is a temporal feedback vertex set.  Therefore $X$ is a feedback vertex set for the underlying graph.
\end{proof}

From Lemma~\ref{lem:FVS OP-TIGr} we can see that, to find a minimum temporal feedback vertex set, it suffices to find a minimum feedback vertex set for the underlying graph, which by Lemma~\ref{lem: OP interval union} is an interval graph.  The algorithm in \cite{CHINLUNGLU1997107} solves weighted feedback vertex set in linear time on interval graphs; by letting all vertices have the same weight this is also a linear time algorithm for unweighted feedback vertex set. This can then be used to find a minimum feedback vertex set of the underlying graph, giving our result.

\begin{theorem}
 \textsc{Non-Strict Temporal Feedback Vertex Set} on order-preserving temporal interval graphs can be solved in linear time, provided the ordering of the vertices is given.
\end{theorem}

As \textsc{Non-Strict Temporal Feedback Vertex Set} can be solved efficiently on any order-preserving temporal interval graph when the ordering is given it can also be solved efficiently on static interval graphs, unit static interval graphs and unit order-preserving temporal interval graphs as these are all also order-preserving. Additionally, for all these subclasses of order-preserving temporal interval graphs we can find the ordering in polynomial time. To complement this result we show that \textsc{Non-Strict Temporal Feedback Vertex Set} is hard on our remaining classes of temporal interval graphs by showing it is hard to solve on unit temporal interval graphs. We show this by a reduction from \textsc{Vertex Cover} on static graphs.

\begin{theoremrep}[\(\star\)]
    \textsc{Non-Strict Temporal Feedback Vertex Set} is NP-hard on unit temporal interval graphs.
\end{theoremrep}
\begin{proof}
    We show this by a reduction from \textsc{vertex cover} on static graphs which asks: given a graph and an integer is there a set of vertices of this size incident to all edges? This is a classically NP-hard problem~\cite{karp1972reducibility}.
    Given a static graph $G=(V,E)$ we construct our temporal graph as follows: let the vertex set be $V \cup E$, that is a vertex in the temporal graph for every vertex and edge in the static graph. 
    Then we construct a snapshot for each edge $uv \in E$ each consisting of the triangle $u,v,uv$ and leave all other vertices isolated.
    We can show this is a unit temporal interval graph by letting each vertex be represented by a length one interval with the three intervals involved in a triangle starting within the range $(0,1)$ and all other intervals disjoint.

First, we show that if there is a temporal feedback vertex set of size $k$ in $\mathcal{G}$ then there is a vertex cover of size $k$ in $G$. Let $S$ be the set of vertices that break all temporal cycles in $\mathcal{G}$ with $|S|=k$. We claim that if there is any vertex $uv\in S$ then the set $S\setminus \{uv\} \cup\{u\}$ is a temporal feedback vertex set still of size at most $k$, this can be seen as the only vertices adjacent to $uv$ are $u$ and $v$ and hence any cycle it is involved in must involve both of these vertices; therefore, removing either $u$ or $v$ is sufficient to replace removing $uv$.
Then we have a feedback vertex set of size at most $k$ that is a subset of $V$, we call this set $X$. 
Suppose $X$ is not a vertex cover of $G$ then there is some edge $uv$ not covered by it, so $u \notin X$ and $v \notin X$. As $X \subseteq V$ we know that the vertex $uv$ of $\mathcal{G}$ is not in $X$. By construction of $\mathcal{G}$ the vertices $u$, $v$ and $uv$ form a cycle, as $\{u,v,uv\} \cap X= \emptyset$ this cycle is not broken and $X$ is not a temporal feedback vertex set which is a contradiction. Hence $X$ must be vertex cover of $G$.

Next, we show that if there is a vertex cover of size $k$ in $G$ then there is a temporal feedback vertex set of size $k$ in $\mathcal{G}$. Let $S$ be the vertex cover of $G$; we claim that $S$ is also a feedback vertex set of $\mathcal{G}$.
Suppose $S$ is not a feedback vertex set of $\mathcal{G}$, then there is some cycle in $\mathcal{G}$ that contains no vertices of $S$.
First suppose this cycle contains only vertices from $V$, then consider a pair of adjacent vertices in this cycle $u$ and $v$, the edge $uv$ is then not incident to any vertex in $S$ and $S$ is not a vertex cover of $G$ which is a contradiction.
Therefore there must be some vertex $uv$ in the unbroken cycle of $\mathcal{G}$, by construction $uv$ is adjacent only to the two vertices $u$ and $v$ incident to $uv$ in $G$. Hence, this cycle must also involve $u$ and $v$, the edge $uv$ in $G$ is then not incident to any vertex in $S$ and $S$ is not a vertex cover of $G$ which is a contradiction. Therefore, $S$ is a feedback vertex set of $\mathcal{G}$.
\end{proof}

\section{Future Work}
One natural open problem remaining after this work is the complexity of recognition of order-preserving temporal interval graphs. This open problem was first posed by Hermelin et al. \cite{hermelin2023temporal} and it remains the only one of our classes of temporal interval graphs for which this question is not yet resolved.

In this work we did not address questions of parameterised complexity. It would interesting to consider whether \textsc{Temporal Dominating Set} or \textsc{Non-Strict Temporal Feedback Vertex Set} are FPT when parameterised by measures that capture the distance from order-preserving temporal interval graphs such as the order-preserving vertex deletion metric \cite{hermelin2023temporal} or the shuffle number \cite{fluschnik2020temporal}.

Finally, it would be interesting to identify further temporal problems which become tractable on some classes of temporal interval graphs. Natural first candidates would be other temporal interpretations of feedback vertex set. 
\bibliography{ref}
\end{document}